\documentclass[pdflatex,sn-mathphys-num]{sn-jnl}

\usepackage{relsize,exscale}
\usepackage{graphicx}%
\usepackage{multirow}%
\usepackage{amsmath,amssymb,amsfonts}%
\usepackage{amsthm}%
\usepackage{mathrsfs}%
\usepackage[title]{appendix}%
\usepackage{xcolor}%
\usepackage{textcomp}%
\usepackage{manyfoot}%
\usepackage{booktabs}%
\usepackage{algorithm}%
\usepackage{algorithmicx}%
\usepackage{algpseudocode}%
\usepackage{listings}%

\theoremstyle{thmstyleone}%
\theoremstyle{thmstyletwo}%

\theoremstyle{thmstylethree}%

\usepackage{aas_macros}
\usepackage{orcidlink}
\def\vec#1{\boldsymbol{#1}}
\begin{document}

\title[Quark Model]{The quark model of baryons: history and developments\footnote{Based on an invited talk given at 
		NSTAR 2026, the 15th International Workshop on the Physics of Excited Nucleons, Seville (Spain), September 7-11, 2026}}


\author*[1]{\fnm{Jean-Marc} \sur{Richard\email{j-m.richard@ip2i.in2p3.fr}\,{\orcidlink{0000-0001-6459-765X}}}   }

%

\affil*[1]{
	 \orgname{ Universit\'e Lyon 1, CNRS, IP2I, UMR 5822\\ }, \orgaddress{\street{4 rue Enrico Fermi}, \city{Villeurbanne}, 
	 	 \state{Auvergne-Rh\^one-Alpes}, \country{France}}}

%


\abstract{
		We present the quark-model picture of baryons, highlighting both its major successes and its limitations. We discuss some of the most debated issues, such as the Roper resonance, diquark clustering, the relationship between quark-antiquark interactions in mesons and quark-quark interactions in baryons, and the role of three-body forces.
}


%
%

\gdef\orcid#1{\href{#1}{\orcidlogo}}
%
%




\maketitle

\section{Introduction}
In the early days of baryon spectroscopy, resonances such as the $\Delta$ were described in terms of the $\pi$-$N$ interaction. In particular, the celebrated Chew--Low model \cite{Chew:1957tf} accounted for the $\Delta$ as a state with isospin and spin $I=S=3/2$.
Unfortunately, the next resonance was predicted to have $I=S=5/2$, but no such state was observed, and the other experimentally known states could not be satisfactorily explained.

The advent of the quark model was therefore a major breakthrough, as it provided a simple explanation of the main features of the baryon spectrum.
Paradoxically, the quark model of baryons is now largely being set aside in favor of effective field theories, dynamically generated resonances, chiral models, and other approaches. In a very schematic sense, this amounts to a return to the Chew--Low picture, albeit with better theoretical motivation, a more solid foundation, and more powerful tools.

Another paradox is that explicit quark models were first developed for baryons as three-body systems, whereas quark models of mesons as two-body systems really took off only after the discovery of charmonium states and their interpretation as $c\bar c$ bound states, where~$c$ denotes the charm quark.

In this review, I present the harmonic-oscillator (HO) model, its various improvements and corrections, attempts to solve the three-quark problem using more realistic potentials, and extensions to heavy baryons. I also briefly revisit several long-standing issues, including the splittings induced by anharmonic corrections, the comparison between the internal dynamics of mesons and baryons, the role of three-body forces, and diquark clustering.

\section{History}
\subsection{Strangeness and the onset of the quark model}
The development of our current understanding of baryon physics has involved numerous important contributions. Its early history includes, of course, the discovery of the neutron and the evidence for isospin symmetry based on SU(2).

A particularly striking event was the discovery in cosmic rays of a positively charged particle with a mass about 990 times that of the electron. The discovery was made by Leprince-Ringuet et al.~\cite{Leprince:1944} at L'Argenti\`ere, in the French Alps, near the Italian border. This particle, later dubbed the $K^+$ meson, was subsequently confirmed in experiments at Pic-du-Midi, in the Pyrenees near the Spanish border. Evidence for the $\Lambda$ hyperon was also found there \cite{1947Natur.160..855R}. The latter was later confirmed in balloon-borne experiments in Australia \cite{1950PhRv...80.1099H}.


The subsequent developments are well documented. See, e.g., \cite{Bettini:2014bla} and refs.\ there. Pais, Gell-Mann, Peaslee and others introduced a selection rule that suppresses the strong decays of these new particles into ordinary pions and nucleons, and explained their production in pairs. The quantum number \emph{strangeness} was introduced to characterize these particles. It is conserved in strong interactions but violated in weak decays.

With the extension of isospin symmetry from SU(2) to SU(3), interesting patterns emerged, both in the symmetry itself and in its breaking. In particular, nine ground-state baryons with spin 3/2 were identified, with masses increasing approximately linearly with strangeness:
\begin{equation}
	\delta=\Sigma^*-\Delta\simeq \Xi^*-\Sigma^*~,
\end{equation}
This pattern led to the prediction of a tenth spin-3/2 baryon, completing a SU(3) decuplet. This state, with strangeness $-3$, was expected to have a mass given by
\begin{equation}
	\Omega\simeq \Xi^*+\delta~,
\end{equation}
and was indeed discovered at Brookhaven in 1964 by Samios et al.\ \cite{Barnes:1964pd}.\footnote{Remarkably, another major discovery was made at the same laboratory in the very same year: CP violation~\cite{Christenson:1964fg}.} For further details and references, see, e.g., \cite{Pais1986InwardBound,ezhela1996particle}.

Once it was established that the lightest hadrons could be organized into SU(3) octets, decuplets, and higher-dimensional representations, the idea emerged that the fundamental representation, of dimension 3, was populated by particles that had not yet been observed. The known representations could then be constructed by combining this triplet with itself or with its conjugate, denoted by $\bar 3$. The quark model was born.

Zweig's motivation was somewhat different, yet complementary. He described his ideas in several review papers \cite{Zweig:1980nu,Zweig:2010jf}. See also \cite{Bettini:2014bla}. In a nutshell, the preferential decay $\phi\to K\bar K$, despite its limited phase space, suggests that the decay mechanism is governed by the internal structure of the $\phi$ meson. This is now textbook material: the $\phi$ meson is predominantly an $s\bar s$ state, corresponding to ideal mixing, and the celebrated Zweig rule provides a useful guide to understanding the patterns of strong decays.

Several other physicists also contributed to the formulation of this rule. It is sometimes referred to as the OZI rule, after Okubo, Zweig, and Iizuka, or even as the A-Z rule, to acknowledge other contributors, such as Florian Scheck. A surprise came in 1974 (and again in 1977), when the $J/\psi$ (and the $\Upsilon$) was discovered. See, e.g., \cite{Ellis:2025nkm}. The width of $J/\psi$ and $\Upsilon$ turned out to be even smaller than expected from an extrapolation of the properties of the $\phi$ meson to heavier vector mesons with hidden flavor. The Zweig rule was thus taken very seriously.
\subsection{The quark model of baryons} 
In the early days of quark physics, several explicit models of hadrons in terms of their constituent quarks were proposed; see, e.g., \cite{Morpurgo:1965xy}. However, most of these approaches were never developed into full-fledged models capable of reproducing the experimental data. By contrast, the harmonic-oscillator model of baryons and its generalizations gave rise to an extensive and fruitful literature. Some of the main contributors will be cited along the text.

From the outset, the question of quark statistics was addressed, notably by Greenberg~\cite{Greenberg:1964pe,Greenberg:2015ecc}. This work led to one of the main motivations for introducing color.

In 1964--65, the first explicit quark-model wave functions were constructed, raising the question of how to reconcile quark statistics with the observed baryon states. In his celebrated lectures at the Les Houches Summer School~\cite{Dalitz:1965fb}, Dalitz laid the foundations for a detailed description based on the harmonic oscillator. He subsequently developed this approach further with his collaborators, while other groups also explored similar ideas.

Before Dalitz's lectures in 1965, attention had focused mainly on the \emph{horizontal} properties of the spectrum, i.e., how the ground states change as the strangeness decreases. We have already mentioned the equal-spacing rule for the decuplet. Another famous relation is the Gell-Mann--Okubo mass formula,
\begin{equation}
	{\displaystyle {\frac {N+\Xi }{2}}={\frac {3\Lambda +\Sigma }{4}}~.}
\end{equation}
Following Dalitz's pioneering contributions, greater attention was devoted to the \emph{vertical} properties of the spectrum, i.e., the pattern of excited states.

The \emph{harmonic-oscillator} model of baryons relies on the simple observation that, for equal constituent masses, the three-body Hamiltonian
\begin{equation}
	H=\sum_i \frac{\vec p_1^2}{2 m_i}+ K\,\sum_{i<j} r_{ij}^2~,
\end{equation}
can be rewritten as
\begin{equation}
	H=\text{c.m.}+\frac{\vec p_\rho^2}{m}+\frac{\vec p_\lambda^2}{m}+\frac32 \,K\,(\vec{\rho}^2+\vec{\lambda}^2)=\text{c.m.}+h_\rho+h_\lambda~,
\end{equation}
where $m_i=m$. For $\{m_i\}=\{m,m,M\}$, whether $m>M$ or $m<M$, one obtains
\begin{equation}
	H=\text{c.m.}+\frac{\vec p_\rho^2}{m}+\frac{\vec p_\lambda^2}{\mu}+\frac32 \,K\,(\vec{\rho}^2+\vec{\lambda}^2)=\text{c.m.}+h_\rho+h_\lambda~,
\end{equation}
with $3/\mu=2/M+1/m$.

Here we use the standard notation for the Jacobi coordinates,
\begin{equation}
	\vec \rho=\vec r_2-\vec r_1~,\quad \vec\lambda=(2\,\vec r_3-\vec r_1-\vec r_2)/\sqrt3~,
\end{equation}
which underlies the widely used distinction between $\rho$-type and $\lambda$-type excitations.

Each of the two oscillators, $h_\rho$ and $h_\lambda$, has a set of degenerate energy levels labeled by the excitation quantum numbers $N_\rho$ and $N_\lambda$, which take the values $0,1,2,\ldots$. These quantum numbers combine the number of radial nodes with the orbital angular momentum: $
N_{\rho,\lambda}=2\,n_{\rho,\lambda}+\ell_{\rho,\lambda}$. 
The baryon states in the harmonic-oscillator (HO) model are labeled by the total excitation quantum number $N=N_\rho+N_\lambda$. States with the same $N$ may differ in their orbital content and permutation symmetry. They must therefore be combined with appropriate spin-flavor wave functions transforming under SU(2)$\otimes$SU(3) to construct states with the required overall symmetry.
This is the origin of the notation that specifies the dimension of an SU(6) representation together with the spin and parity, such as $[56,0^+]$ and $[70,1^+]$. These labels, which can still be found in the literature, may seem cryptic to newcomers.
\subsection{Anharmonic corrections}
The HO model described above is rather crude and, in particular, exhibits too many degeneracies. It can be made more realistic by including anharmonic corrections of the form
\begin{equation}\label{eq:anhar}
	v(r_{ij})-K\, r_{ij}^2~,
\end{equation}
treated in first-order perturbation theory. See, e.g., \cite{Hey:1982aj} for a comprehensive review. For a given choice of $v$, the parameter $K$ becomes a variational parameter, adjusted to minimize the correction arising from \eqref{eq:anhar}.

Some approaches have occasionally stretched the textbook rules, in particular the requirement that first-order corrections should remain smaller than the spacing between the unperturbed energy levels. For instance, anharmonic effects have been invoked to shift the Roper resonance from the $N=2$ shell to the $N=1$ shell! See Sec.~\ref{sec:Roper}.
\subsection{Solving the three-body problem}
A further step towards a more realistic description consists in solving the three-quark problem with a typical pairwise potential (for the factor of $1/2$, see Sec.~\ref{sub:meson-baryon}):
\begin{equation}
	V=\frac12\, \sum_{i<j} \Bigl( -\frac{a}{r_{ij}}+ b\,r_{ij}\Bigr)+ \text{spin terms}~,	
\end{equation} 
This can be done using Faddeev equations \cite{Silvestre-Brac:1985aip} or a hyperspherical expansion \cite{Giumaraes:1981gn,Richard:1983mu}.

Another approach is based on variational methods. While expansions in a harmonic-oscillator (HO) basis tend to have difficulty reproducing short-range correlations, the Gaussian expansion method has proved quite effective. Its widespread use owes much to the tools and refinements developed by Hiyama et al.~\cite{Hiyama:2003cu} and Varga and Suzuki~\cite{Varga:1995dm}.
\subsection{Magnetic moments}
One of the most striking results of the ``prehistory'' of the quark model was the measurement of the proton magnetic moment \cite{1933ZPhy...85....4F}. Its value turned out to be much larger than expected for a point-like particle, namely
\begin{equation}
	\mu_p\simeq 2.793 \,\frac{e}{2\,m_p}~.
\end{equation}
Perhaps one of the most remarkable features of the quark model is that it provides a very simple and natural explanation of the measured magnetic moments. Using
\begin{equation}
	\mu_u=\frac{2\,e/3}{2\,m_u}~,\quad
	\mu_d=\frac{-e/3}{2\,m_d}~,\quad
	\mu_s=\frac{-e/3}{2\,m_s}~,
\end{equation}
with $m_u=m_d\sim 0.34\,$GeV and $m_s\sim 0.54\,$GeV, together with the simplest spin wave functions, such as
\begin{equation}
	\frac{1}{\sqrt2}\left[|\uparrow\,\uparrow\,\downarrow\rangle
	-|\uparrow\,\downarrow\,\uparrow\rangle\right]
\end{equation}
for the spin-up $\Lambda=(sud)$, one obtains a remarkably good description of the magnetic moments of the lowest baryon octet. Lipkin, among others, often emphasized the striking agreement between the effective quark masses that reproduce the magnetic moments and those used in calculations of the baryon spectrum \cite{Lipkin:1989zq}.
\subsection{Hyperfine interactions}
Among the various ``anharmonic corrections'', the spin-spin interaction plays a crucial role in placing the spin-3/2 states above their spin-1/2 counterparts, and also contributes to other mass splittings.

Lipkin \cite{Lipkin:2004gd} often emphasized the pioneering work of Sakharov and Zel'dovich~\cite{Zeldovich:1967rt}, who helped establish what has come to be known as ``chromomagnetism''. In the more recent literature, the contributions of De Rujula, Georgi, and Glashow \cite{DeRujula:1975qlm}, the MIT group~\cite{DeGrand:1975cf}, and Isgur and Karl \cite{Isgur:1979be} are the most frequently cited.

In the simplest constituent quark models, the spin-spin interaction reads
\begin{equation}\label{eq:spin-spin}
	V_{ss}=\sum_{i<j}{g_{ss}\,\frac{\delta^{(3)}(\vec r_{ij})}{m_i\,m_j}\, \vec{\sigma}_i.\vec{\sigma}_j}~,
\end{equation}
where, in the one-gluon-exchange model, the coupling $g_{ss}$ is related to the QCD coupling constant $\alpha_s$. This interaction has several important consequences:
\begin{itemize}
	\item The $\Delta$ lies above the $N$, the $\Sigma^*$ above the $\Sigma$, and so on.
	\item Although the $\Sigma$ and $\Lambda$ baryons have the same total value of $\sum \vec{\sigma}_i.\vec{\sigma}_j=-3$, the $\Sigma$ lies above the $\Lambda$. In the latter, the attractive interaction is concentrated in the light-quark pair~\cite{LeYaouanc:1976ne}.
	\item A comparison of the spin-spin mass shifts, for instance $\delta(\Delta(qqq))$ and $\delta(\Omega^-(sss))$, shows that their ratio varies less rapidly with the quark masses than the naive scaling factor $m_q^2/m_s^2$ would suggest. This is because the expectation value of the contact operator is larger in the $\Omega^-$.
	\item Since treating the zero-range operator \eqref{eq:spin-spin} beyond first-order perturbation theory is delicate, especially when the interaction is attractive, it is often replaced by a smeared delta function, at the cost of introducing an ad hoc parameter.
\end{itemize}

Another consequence of the chromomagnetic interaction \eqref{eq:spin-spin} is the negative charge radius of the neutron, experimentally determined to be $\langle r^2\rangle\sim -0.116\, {\rm fm}^2$~\cite{ParticleDataGroup:2026mpi}. In the quark model, the $dd$ pair is in a spin-triplet state, with a repulsive $\vec\sigma_1\cdot\vec\sigma_2=1$ interaction, whereas the $ud$ pairs have an average $\langle\vec\sigma_3\cdot\vec\sigma_{1,2}\rangle=-2$, corresponding to an attractive interaction. As a result, the $u$ quark is closer to the center than the $d$ quarks. Note, however, that the pion cloud is also expected to contribute, in particular through the loop $n\leftrightarrow p+\pi^-$.

The spin-spin interaction, particularly in the one-gluon-exchange model, is often accompanied by a tensor interaction. The latter affects the $\Delta\to N+\gamma$ transition and other properties~\cite{Isgur:1981yz}. A rather unusual proposal by Goldhaber and Sternheimer was to measure the quadrupole deformation of the $\Omega^-$ baryon by studying the fine structure of exotic atoms containing an $\Omega^-$. This idea prompted further investigations of the quadrupole moments of decuplet baryons within the quark model~\cite{Richard:1981mt,Buchmann:2002xq}.

\section{Some debated issues}
\subsection{From mesons to baryons}\label{sub:meson-baryon}
As already mentioned, somewhat surprisingly, the three-quark problem was tackled before the quark-antiquark problem in meson physics. Interest shifted dramatically after the discovery of the $J/\psi$ and its interpretation as a $c\bar c$ bound state. A unified treatment of mesons and baryons was urgently needed, and the gap was filled by the work of Stanley and Robson and others \cite{Stanley:1980fe,Bhaduri:1980fd,Richard:1980tg,Greenberg:1981xn}.
A broad consensus has since emerged:
if one restricts oneself to a \emph{pairwise} potential of the form $\sum v(r_{ij})$ and treats color as a global quantum number, in much the same way as isospin is treated in nuclear physics, the interaction between two constituents can be decomposed into color-singlet exchange and color-octet exchange contributions. For the pair (1,2), for instance, one can write
\begin{equation}
	v(r)=v_1(r)+ \tilde\lambda_1.\tilde\lambda_2\,v_8(r)~,
\end{equation}
where $\tilde\lambda$ denotes the eight generators of SU(3), with suitable modifications for antiquarks. Clearly, the color-independent term $v_1$ cannot be dominant or contribute to confinement; otherwise, all hadrons would tend to bind together. The simplest and most natural choice is therefore to retain only the octet-exchange term. This leads to the famous ``$1/2$'' factor:
\begin{equation}
	V(\vec r_1,\vec r_2,\vec r_3)=\frac12\,\sum_{i<j} V_{q\bar q}(r_{ij})~,
\end{equation}
which is consistent with phenomenology \cite{Stanley:1980fe,Bhaduri:1980fd,Richard:1980tg,Greenberg:1981xn}. The same prescription can be generalized to multiquark systems and hadron-hadron interactions:
\begin{equation}
	V(\vec r_1,\dots)=-\frac{3}{16}\,\sum_{i<j}\tilde\lambda_i.\tilde\lambda_j\, V_{q\bar q}(r_{ij})~,
\end{equation}
Possible deviations from the ``$1/2$'' relation between mesons and baryons may arise in the non-confining part of the potential and, of course, from the presence of three-body forces, as discussed in the next section.
\subsection{String picture}
\begin{figure}[h!]
	\centering
	\raisebox{1cm}{\includegraphics[width=0.2\linewidth]{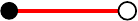}}
	\qquad 	\includegraphics[width=0.2\linewidth]{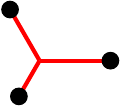}
	\caption{String picture of mesons (left) and baryons (right).}
	\label{fig:strings-fig1}
\end{figure}

It was recognized early on that the linear behavior of meson Regge trajectories, relating $M^2$ to $J$, emerges quite naturally if the quark-antiquark potential becomes linear at large distances, $V\to \sigma\,r$, provided that relativistic kinematics is adopted. This picture is illustrated schematically in Fig.~\ref{fig:strings-fig1}, left.
In modern terms, the quark and antiquark are connected by a tube of gluonic flux with approximately constant cross section and energy density.

The extension of this picture to baryons was proposed by Eguchi, Artru, Cutkosky, Hendrick, Dosch and Muller \dots; see \cite{Eguchi:1975id,Artru:1974zn,Cutkosky:1977mf,Dosch:1975gf}. If this prescription is taken seriously when estimating the hadron spectrum in a constituent quark model, the long-range part of the interaction is $\sigma\,r$ for mesons and
\begin{equation}\label{eq:Fermat}
	\sigma\,\min_J(r_{1J}+r_{2J}+r_{3J})~,
\end{equation}
for baryons, where $J$ denotes the junction. See, in particular, \cite{Dosch:1975gf,Cutkosky:1977mf,Gromes:1979xn,Hasenfratz:1980ka,Carlson:1982xi}. Finding this minimum is the classical Fermat-Torricelli problem, later generalized by Steiner and others.

Computing this minimum at every evaluation of the potential in a hyperspherical or variational calculation can be somewhat demanding. The seemingly obvious approach is to locate $J$ by numerical minimization, as done, for instance, in \cite{Richard:1983mu,Silvestre-Brac:2003ybk}. However, the minimal value of $\sum r_{iJ}$ can be obtained directly using the Melzak construction \cite{a899cc5b-4c85-34dd-8619-9119ea4a8212,Ay:2009zp}. In essence, the minimal sum of distances is equal to the distance from one of the quarks to the corresponding Melzak point, constructed using an external equilateral triangle on the side formed by the other two quarks.

\begin{figure}[!ht]
	\centering
	\includegraphics[width=0.5\linewidth]{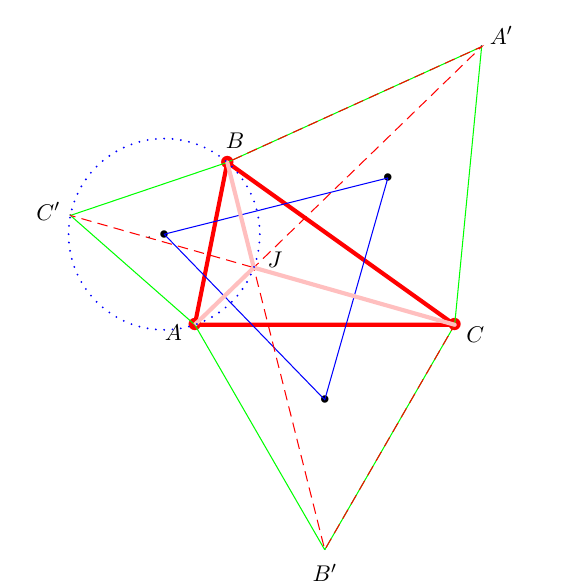}
	\caption{The minimal sum of distances from the three quarks $A$, $B$, and $C$ of a baryon is given by the Fermat-Torricelli problem. The minimum is attained when the junction $J$ sees each side under an angle of $120^\circ$. This construction is closely related to Napoleon's theorem: if external equilateral triangles are constructed on the sides of a triangle, their centers form an equilateral triangle. Here, $JA+JB+JC=AA'=BB'=CC'$.}
	\label{fig:napo}
\end{figure}

The string configuration, with angles of $120^\circ$ at the junction, provides another example of how symmetry emerges from a triangle, alongside the theorems of Napoleon and Morley; see, e.g., \cite{coxeter1989introduction}. See Fig.~\ref{fig:napo}.

Unfortunately, solving the three-quark problem with the $Y$-shaped potential \eqref{eq:Fermat}, rather than with the simpler prescription $(\sigma/2)\,(r_{12}+r_{23}+r_{31})$, makes little difference to the results. More interesting differences between the naive additive model with pairwise color-dependent interactions and potentials inspired by string dynamics emerge in the multiquark sector.
\subsection{Diquarks}
The idea of diquarks is quite old, although it is regularly reinvented without much credit being given to the pioneers, a practice that is unfortunately all too common in hadron spectroscopy.

For instance, as early as 1977, Cutkosky and Hendrick \cite{Cutkosky:1977kd} and in 1981 Forsyth and Cutkosky \cite{Forsyth:1980tk} presented arguments warning about diquarks, referring to much earlier claims, including the seminal paper by Lichtenberg et al.~\cite{PhysRev.167.1535}.

There are several motivations for introducing diquarks. The most popular is that the quark-diquark picture offers an explanation for the long-standing puzzle of missing states: the conventional quark model predicts many states that have not been observed experimentally. Nathan Isgur, who gave brilliant talks at conferences such as the NSTAR series, used to point out that in typical experiments, a pion, kaon, or photon is scattered off a nucleon, favoring final states in which a single quark in the target is excited. Thus, in Isgur's view, the missing states are not really absent; their production is simply suppressed. See, e.g., his review papers \cite{Isgur:1992td,Isgur:1996ka}.

The experimental situation has changed dramatically over the past few decades, thanks in particular to photoproduction measurements. See, for instance, the review by Burkert, Eichmann, and Klempt \cite{Burkert:2025coj}. Nowadays, the number of experimentally observed states is actually too large to be accommodated within a simple quark-diquark picture. Both sets of internal degrees of freedom appear to be necessary to account for the spectrum.

The question remains whether a simple quark-diquark description provides a good approximation for some states of the genuine three-quark systems. Such an approach amounts to a two-step procedure: first, estimating the diquark mass from the $q_1q_2$ dynamics alone, and then treating the baryon as a two-body system, $(q_1q_2)-q_3$. In reality, however, the interaction between $q_1$ and $q_2$ is modified by the presence of the third quark. For instance, in the harmonic-oscillator (HO) case, the identity
\begin{equation}\label{eq:diquark-HO}
	r_{12}^2+r_{23}^2+r_{31}^2=\mathbf{\frac32}\,r_{12}^2+
	2 r_{3-12}^2~,
\end{equation}
shows that the effective potential acting on the $q_1q_2$ pair is $50\,\%$ stronger than one would obtain from the $r_{12}^2$ term alone. By contrast, the third quark behaves as if the color charges of quarks 1 and 2 were concentrated at their midpoint, somewhat reminiscent of Gauss's theorem in electrostatics.

For a linear potential, assuming that the two heavy quarks have an isotropic spatial distribution with root-mean-square radius $R$, one can readily show that the average combined linear potential experienced by the light quark is
\begin{equation}
	\langle r_{31}+r_{32}\rangle = 2\,r_{3-12}\left(1+ \frac{R^2}{3\;r_{3-12}^2}\right)~,
\end{equation}
rather than the value $2\,r_{3-12}$ obtained in the naive diquark approximation. The latter therefore underestimates the potential energy and is not variationally consistent.

One way to address this difficulty is to calculate the interaction with the third quark by averaging over the diquark's spatial distribution. However, this corrects the $\lambda$ contribution, whereas the main effect of the finite size of the $q_1q_2$ pair appears in the $\rho$ contribution.

The discussion has often focused on orbitally excited states, more precisely, on the lowest-lying state for each value of the spin $J$, which defines the leading Regge trajectory in the traditional terminology. Several authors (and here again, some ideas have been rediscovered more than once!) have pointed out that, within a quark-diquark picture, the slope of the Regge trajectory, namely the dependence of $M^2$ on $J$, is the same as in a quark-antiquark system. This is consistent with the empirical observation that meson and baryon Regge trajectories have approximately the same slope.

\begin{figure}[h]
	\centering
	\includegraphics[width=0.7\linewidth]{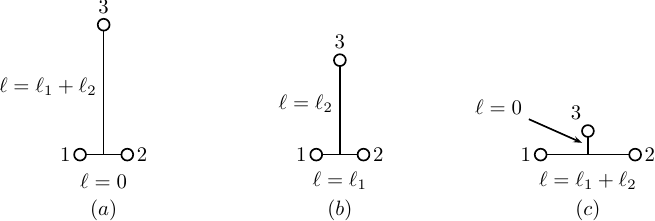}
	\caption{Possible ways of sharing the angular momentum in a baryon. Adapted from Eguchi~\cite{Eguchi:1975id}.}
	\label{fig:angular-eguchi}
\end{figure}

An early example is the paper by Eguchi, dating back to 1975~\cite{Eguchi:1975id}. Figure~\ref{fig:angular-eguchi}, redrawn from that paper, illustrates the different ways in which the angular momentum can be shared within a baryon. Configuration $(a)$ with a quark and a diquark is favored over $(b)$ and $(c)$ as a way of accounting for the slope of the Regge trajectories. At that stage, however, the diquark was introduced essentially as an ad hoc assumption to explain this observation. Later, Andr\'e Martin~\cite{Martin:1986rtr} demonstrated that, in a broad class of symmetric quark models, a quark-diquark configuration emerges dynamically along the leading Regge trajectory, with configuration (a) becoming dominant at large $J$.

It has also been pointed out that, in the quark-diquark model (see, e.g., the very recent paper by Gao and Harada \cite{Gao:2026jsg}), if chiral dynamics leads to nearly degenerate $0^+$ and $0^-$ diquarks, and if baryons are described as systems composed of a quark and a diquark, the spectrum contains nearly degenerate parity doublets. The existence and interpretation of such parity doublets is a long-standing issue. See, e.g., the review by Burkert et al.\ in the book devoted to 50 years of QCD \cite{Burkert:2022adb}.

In everyday discussions, the term ``diquark'' is often used simply as a convenient shorthand notation for a quark-quark pair. In particular, the labels ``good diquark'' and ``bad diquark'' have been introduced as mnemonic devices to distinguish between the cases in which the chromomagnetic interaction is attractive (color antitriplet, spin $S=0$) and repulsive (spin $S=1$). See, e.g., the review \cite{Jaffe:2005zz} and the references therein to papers by Jaffe, Wilczek, and others. The problem is that the notions of good and bad diquarks have sometimes been taken too literally, as if they imposed strict selection rules on the allowed multiquark configurations, without due consideration of alternative color states and other types of correlations.
\subsection{Level order}\label{sec:Roper}
In 2025, the celebration of the 90th birthday of our colleague David Roper provided a good opportunity to review some of the spectral properties of three confined particles~\cite{Richard:2025nvn}. Let us briefly summarize the main points here.

\begin{figure}[!hb]
	\centering
	\includegraphics[width=0.4\linewidth]{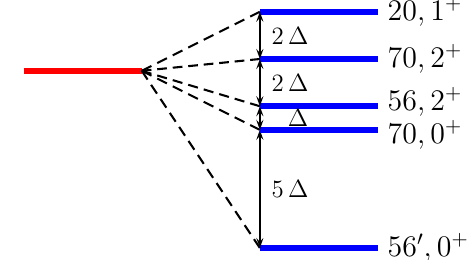}
	\includegraphics[width=0.4\linewidth]{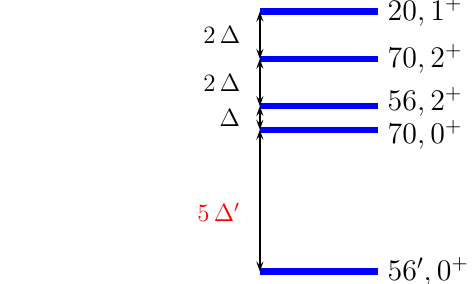}
	\caption{Left: splitting of the $N=2$ HO level due to anharmonic corrections. Right: modified splitting pattern when three-body forces or a more general hypercentral interaction are used as the starting point.}
	\label{fig:HO-N2}
\end{figure}

First, rigorous results on the three-body problem are scarce, in contrast to the two-body case. Nevertheless, the quark model has stimulated some progress in understanding systems of three confined quarks. The discussion initially focused on the splitting of the $N=2$ multiplet of the harmonic oscillator (HO), which contains both radial excitations of the ground state and orbital excitations with angular momenta $L=0$, $1$, or $2$. Treating anharmonic corrections to first order yields the splitting pattern shown in Fig.~\ref{fig:HO-N2},
This pattern suggests that the Roper resonance, denoted here by $56',0^+$, could become degenerate with the $N=1$ level. One should bear in mind, however, that first-order perturbation theory is valid only if the energy shifts remain small compared with the spacing between the unperturbed levels.

It has been observed that the level spacing can be modified, potentially bringing the Roper resonance closer to the observed position, either by including a three-body interaction or by starting from a more general hypercentral interaction $V_0(\rho^2)$, with $\rho^2\propto \sum r_{ij}^2$. See the right panel of Fig.~\ref{fig:HO-N2}.

Nevertheless, numerical solutions of the three-body problem with plausible interquark potentials consistently place the Roper resonance above the first orbital excitation, whereas experimentally the two states are nearly degenerate, with the Roper resonance lying even slightly lower. An explanation was proposed in Ref.~\cite{Hogaasen:1982rb}. For a symmetric local interaction, whether of two-body or three-body origin, the ground state is described very accurately by the hypercentral approximation, in which the radial wave function satisfies
\begin{equation}\label{eq:hypercentral}
	-u''(\rho)+\frac{\ell(\ell+1)}{\rho^2} u(\rho)+ m \,V_0(\rho)=m\,E_0 \,u(\rho)~,
\end{equation}
with $\ell=3/2$. The Roper resonance corresponds to the second eigenstate of the same equation, with energy denoted by $E_0^*$. The first orbital excitations are described by the same equation, but with $\ell=5/2$ and $E_0$ replaced by $E_1$; remarkably, the effective potential $V_0$ remains unchanged. One can therefore invoke the theorem established for quarkonium, relating $\ell$ and $\ell+1$ spectra, as reviewed, for example, in~\cite{Grosse:847188}, to deduce that $E_1<E_0^*$ for any physically reasonable local potential.

Similar studies have been carried out for higher HO levels \cite{Richard:2025nvn}.

Another debated issue is convexity in flavor space. For the ground state of a two-body system interacting through a given potential (flavor independent), it is straightforward to show that the energies satisfy
\begin{equation}
	mm+M\!M\le 2 \,Mm~,
\end{equation} 
where the notation refers to the ground-state energies for the corresponding constituent masses. This inequality can be tested by comparing the $c\bar c$, $b\bar b$, and $b\bar c$ systems. If one solves the three-quark problem using the same potential but varying the quark masses, one observes the analogous relation
\begin{equation}\label{eq:convec-baryon}
	mm\mu+MM\mu\le 2 \,Mm\mu~,
\end{equation}
although this inequality cannot be established rigorously in general. Indeed, it is violated for some unrealistically sharp potentials and large mass ratios, and is therefore not universal in the mathematical sense~\cite{Nussinov:1983hb,Richard:1985cu,Lieb:1985aw,Martin:1986da}.
\section{Heavy baryons}
\subsection{Baryons with one heavy quark}
The $J/\psi$ meson was discovered at Brookhaven and SLAC in November 1974 and was soon identified as a bound state of the charm quark $c$ and its antiquark $\bar c$. Remarkably, the charm quark had been predicted to explain certain properties of the weak decay of the $K$ meson \cite{Glashow:1970gm}. In May 1976, a meson with open charm was identified \cite{Goldhaber:1976xn}. Evidence for the $\Lambda_c$ baryon was subsequently reported at Brookhaven \cite{Cnops:1978me} and CERN. Today, several charmed baryons have been identified. A similar story unfolded in the beauty sector, with the discovery of the $\Upsilon$, composed of $b\bar b$, followed by evidence for mesons and baryons containing open beauty.

There is no particular difficulty in applying the HO model or, more generally, a potential model to $Qqq$ configurations containing one heavy quark ($c$ or $b$) and two light quarks ($u$, $d$, or $s$), with reasonable predictive accuracy. For instance, when the $\Omega_b=(bss)$ was first observed by the D\O\ collaboration at Fermilab, the measured mass was found to be higher than the predictions of quark-model calculations. Subsequent experiments at Fermilab and, later, at CERN \cite{ParticleDataGroup:2026mpi} provided further data in better agreement with the predictions of potential models.

Before the discovery of charmed and beauty baryons, interesting discussions had already taken place concerning their hyperfine splittings. In particular, it was predicted that
\begin{itemize}
	\item $\Sigma_Q-\Lambda_Q$ would vary only slowly as $m_Q$ increases, since this splitting is governed mainly by the dynamics of the light quarks.
	\item $\Sigma_Q^*-\Sigma_Q$ would decrease as $m_Q$ increases.
\end{itemize}
These trends have been confirmed experimentally.
\subsection{Baryons with two heavy quarks}
A candidate for a $ccq$ baryon was tentatively reported by the SELEX experiment at Fermilab \cite{SELEX:2002wqn}, but was not confirmed by other experiments. Later, the $ccu$ and $ccd$ baryons were observed by LHCb \cite{LHCb:2017iph,LHCb:2026pxn}. Again, the constituent quark model can be applied straightforwardly to such configurations, but it is useful to identify possible simplifications.

A quark-diquark picture is certainly tempting, with the diquark formed by the two heavy quarks. However, a difficulty with this naive approach is that the first excitation involves the $QQ$ pair itself. The diquark therefore has to be recalculated for each excited state.

A Born--Oppenheimer approximation is more appropriate, as shown in Ref.~\cite{Fleck:1989mb}. More recently, the Born--Oppenheimer treatment has been extended to hybrids and multiquark systems \cite{Braaten:2014qka,Berwein:2024ztx}. One technical point is worth emphasizing. In a naive calculation, one first derives an effective potential for the $QQ$ pair by considering static heavy quarks in the presence of a light quark of mass $m$, and then solves the $QQ$ problem using this effective potential together with the direct $QQ$ interaction. The leading correction arises from the recoil of the $QQ$ pair. This effect is automatically accounted for if the center-of-mass motion is removed and the Born--Oppenheimer approximation is implemented using Jacobi coordinates \cite{Fleck:1989mb}.

In any case, reliable estimates of $QQq$ baryon properties account for chromoelectric effects, in particular the increasingly strong binding of the $QQ$ pair as the mass of the heavy quark increases. This is a crucial ingredient in understanding the binding of certain multiquark systems~\cite{Lipkin:1986dw,Gelman:2002wf,Richard:2016eis}.
\subsection{Baryons with three heavy quarks}
A ``new deal for baryon spectroscopy,'' as Bjorken put it~\cite{Bjorken:1985ei}. Indeed, triply heavy baryons are expected to involve fewer complications from relativistic effects, chiral dynamics, and couplings to virtual decay channels. Their spectroscopy should therefore provide a particularly clean probe of genuine three-quark dynamics. The $QQQ$ system is the baryonic analogue of charmonium, and offers an additional advantage: unlike quarkonium, it does not undergo quark-antiquark annihilation. It will therefore be particularly instructive to examine the relative positions of Roper-like states and negative-parity excitations.

Since Bjorken's paper, $QQQ$ baryons have been studied using several methods, such as potential models \cite{Richard:2012xw}, holographic models \cite{Andreev:2015riv}, and pNRQCD (potential non-relativistic QCD) \cite{Llanes-Estrada:2013rwa}. In lattice QCD, the masses of $ccc$ and heavier configurations have been estimated by several groups, including Mathur et al. \cite{Dhindsa:2024erk}.

There have even been speculations, based on lattice QCD calculations, about the possibility of stable multibaryon systems made entirely of heavy quarks \cite{Junnarkar:2019equ}. Such systems, however, do not appear to be stable in conventional constituent quark models~\cite{Richard:2020zxb}.

There is certainly interesting physics to be explored in the domain of fully heavy systems, although it is not yet experimentally accessible, except for the $cc\bar c\bar c$ resonances seen at the LHC, see, e.g., \cite{CMS:2025fpt}.
\section{Further discussions}
Several other problems have been identified and repeatedly emphasized in connection with the quark model of baryons. Let us mention a few of them.

The model is nonrelativistic, yet its solutions often involve quarks moving at very high velocities. When comparing the simple quark model with the MIT bag model, Gabriel Karl used to say that one had to choose between relativity and the correct number of degrees of freedom.

While hyperfine effects are well described by a short-range chromomagnetic interaction, the spin-orbit interaction remains puzzling. Isgur and Karl adopted a somewhat ad hoc prescription, setting the spin-orbit potential to zero in order to reproduce the $P$-wave multiplets in the light-quark sector. However, a nonvanishing spin-orbit interaction appears to be necessary to describe excited hyperons and mesons.

Any simple quark model produces hadrons that neither interact with one another nor decay. The need to incorporate pion emission was therefore recognized early on, both to account for hadronic decays and to describe the nuclear interaction between light hadrons. A well-known contribution in this direction was made by G.~E.~Brown and collaborators with their ``cloudy bag'' model, which extended the famous MIT bag model. See, for instance, \cite{Brown:1979ui,Thomas:1981vc,Goldflam:1984ky}.

A related issue is the need for ``unitarization,'' namely, coupling to open or virtual decay channels, or equivalently, in some approaches, the inclusion of higher Fock-state components. This point was emphasized, for example, in \cite{Tornqvist:1984fy,Li:2006nm}. In charmonium, where the $Q\bar Q$ configurations are supplemented by $Q\bar Q q\bar q$ components, the widths of states above the $D\bar D$ threshold can be described reasonably well. However, controlling the dispersive contribution, which produces shifts in the masses, is more difficult. In the baryon sector, the description of certain observables associated with specific resonances is significantly improved by including $qqqq\bar q$ configurations.

The success of the quark model naturally encouraged its application to hadron-hadron interactions. However, many quark-model practitioners have been reluctant to pursue this direction, as it requires cumbersome techniques, such as the resonating-group method (RGM). For instance, $KN$ scattering in the strangeness $S=+1$ channel is described reasonably well in this framework \cite{Bender:1983cw,Lemaire:2001sr}. The $S=-1$ channel is more challenging, as it requires the mixing of three- and five-quark configurations.

The results for nuclear forces have been more mixed. It was recognized early on that the quark model can explain the existence of a repulsive core: as two nucleons approach one another, some quarks are forced to occupy the same quantum states, which is forbidden by the Pauli principle. The underlying mechanism is analogous, at a qualitative level, to the repulsion between two atoms in molecular physics. However, calculating the energy of the six-quark system as a function of the $NN$ separation turns out to be rather delicate. Successive studies have introduced increasingly large sets of orbitals, yet convergence remains difficult to establish~\cite{DiasdeDeus:1978gv,Harvey:1984rq}. One advantage, however, is that the same underlying dynamics applies to $NN$, $\Lambda N$, and other baryon-baryon systems. Extending the approach to include strangeness has indeed yielded interesting results. See, for instance, \cite{Harvey:1980rva,Faessler:1987rp}.

Another, rather different, approach to nuclear forces within the quark model consists in extending the model to include meson-exchange interactions between quarks within a baryon. It then becomes natural to consider the exchange of such mesons between quarks belonging to different hadrons, thereby generating an effective nuclear force between them. This approach has led to a substantial body of work; see, for instance, \cite{Glozman:1995fu,Plessas:2015mpa,Garcilazo:2003wq}.

The quark model has profoundly changed our understanding of $N\bar N$ annihilation. For many years, the dominant picture was based on baryon exchange, by analogy with electron exchange in $e^+e^-$ annihilation. However, this mechanism leads to an annihilation contribution with a range that is much too short. By contrast, describing the transition from a nucleon-antinucleon pair to three mesons leads to a more realistic spatial extent for the annihilation process, governed by the sizes of the hadrons involved \cite{Green:1985yy,Ihle:1988mp}. Further refinements are, of course, needed to account for two-body final states and channels involving kaons.
\section{Outlook}
The quark model of baryons has played a crucial role in establishing the idea that quarks interact to build the hadrons, ultimately paving the way for QCD. The question of quark statistics was particularly important in this development.

Although superseded in many respects by more advanced methods, such as lattice QCD and QCD sum rules, and challenged by alternative approaches, the quark model remains a valuable guide for classifying baryon resonances, investigating the challenging three-body problem in the confining regime, and providing a starting point for exploring exotic multiquark systems.
\subsection*{Acknowledgments}
I would like to thank Jorge Segovia and his colleagues for organizing this workshop in such an inspiring setting, as well as the many colleagues with whom I have had fruitful discussions over the past fifty years.
%

\end{document}